\documentclass[10pt,twocolumn]{article}

\usepackage[a4paper,left=1.7cm,right=1.7cm,top=1.9cm,bottom=1.9cm,columnsep=0.7cm]{geometry}
\usepackage{amsmath,amssymb,mathtools}
\usepackage{booktabs,array}
\usepackage{graphicx}
\usepackage{cuted}
\usepackage{tikz}
\usetikzlibrary{decorations.markings}
\usepackage[most]{tcolorbox}
\usepackage[colorlinks=true,linkcolor=blue!50!black,citecolor=blue!50!black,urlcolor=blue!50!black]{hyperref}
\usepackage{microtype}

\newcommand{\GeV}{\,\mathrm{GeV}}
\newcommand{\TeV}{\,\mathrm{TeV}}
\newcommand{\eV}{\,\mathrm{eV}}
\newcommand{\MeV}{\,\mathrm{MeV}}
\newcommand{\cL}{\mathcal{L}}
\newcommand{\hc}{\text{h.c.}}
\newcommand{\LUV}{\Lambda_{\rm UV}}
\newcommand{\Tr}{\mathrm{Tr}}
\newcommand{\slashed}[1]{\not\!#1}

\newtcolorbox{keyresult}[1]{enhanced,breakable,colback=black!3,colframe=black!55!black,
 boxrule=0.5pt,arc=1pt,left=3pt,right=3pt,top=2pt,bottom=2pt,
 title={#1},fonttitle=\bfseries\small,coltitle=white,colbacktitle=black!55!black,
 attach boxed title to top left={yshift=-0.7mm},boxed title style={size=small,arc=0pt}}

\title{\textbf{Dirac Neutrino Masses Tied to the Charged-Lepton Yukawa Matrix\\ by a Spurious Chiral Symmetry}}
\author{J. Mtskerashvili \\ Tbilisi State University}
\date{December 24, 2026}

\makeatletter
\begin{document}
\twocolumn[
\begin{@twocolumnfalse}
\maketitle
\begin{abstract}
\noindent
In this work we study an extension of the Standard Model in which the Dirac neutrino mass matrix is tied to the charged-lepton Yukawa matrix by a spurion selection rule, $M_\nu\propto Y_e^*$. A heavy $SU(2)_L$ doublet $\Phi$ couples to both $e_R$ and $\nu_R$, while the unique abelian symmetry $U(1)_X$ (up to hypercharge and lepton number) that leaves these couplings invariant forbids the tree-level neutrino Yukawa coupling, the $H^\dagger\Phi$ mixing and a $\Phi$ vev, but it equally forbids the electron Yukawa coupling. This tension lies at the core of the construction: $Y_e$ must be treated as a spurion of $X$, and the resulting statement is a selection rule, not an exact symmetry. We do not explain the overall smallness of the neutrino mass; it resides in an input coefficient $\kappa$. For natural spurion coefficients (benchmark~G) the tree-level induced vev $v'\sim a_3 y_e v/c_e\simeq0.7\,(a_3/c_e)\MeV$ dominates the loop-induced contribution by a factor of order $16\pi^2/y_E$, mapping the model onto the neutrinophilic two-Higgs-doublet model augmented by $y_E$ couplings. The loop-dominated regime (benchmark~C0) survives only in a tuned corner ($a_{3,6}\lesssim10^{-6}$--$10^{-4}$), where flavour theorems require off-diagonal, near-democratic $y_E$. Consequently, the dominant flavour constraint is not the $Z_5$-suppressed $m_\tau$-enhanced $\mu\to e\gamma$ dipole, but tree-level $\Phi^0$-mediated $\mu\to3e$, which together with $\Delta N_{\rm eff}$ pinches the democratic $M=1\TeV$ benchmark into $5.4\times10^{-4}\lesssim r_\tau\lesssim6.8\times10^{-3}$ (for $\mathcal{L}_\Lambda=30$), testable at Mu3e. We also give a flavon realization, secure both the Dirac nature of the neutrinos and the quality of $X$ with discrete gauge symmetries, prove flavour theorems for the loop-induced mass, and analyze the scalar sector.
\end{abstract}
\end{@twocolumnfalse}]
\makeatother

\section{Introduction}\label{sec:intro}

The observation that neutrinos change flavour as they propagate~\cite{Fukuda:1998mi,Ahmad:2002jz} remains the clearest laboratory evidence that the Standard Model (SM) is incomplete. Oscillations require at least two of the three neutrinos to be massive, fix the two squared-mass splittings, $\Delta m^2_{21}\simeq7.4\times10^{-5}\eV^2$ and $|\Delta m^2_{31}|\simeq2.5\times10^{-3}\eV^2$, and show that the leptonic mixing angles are large, in striking contrast with the quark sector~\cite{Esteban:2024eli,ParticleDataGroup:2024cfk}. What oscillations cannot tell us is the absolute scale, which kinematic searches~\cite{Aker:2024} and cosmology~\cite{Planck:2018vyg} place below an eV, or the nature of the mass term. That second question divides the field. Since the SM contains no right-handed neutrino, the economical route is the dimension-five Weinberg operator~\cite{Weinberg:1979sa}, whose ultraviolet completions are the seesaw mechanisms~\cite{Minkowski:1977sc,Yanagida:1979as,GellMann:1980vs,Mohapatra:1979ia} and which makes neutrinos Majorana particles with lepton number violated by two units. The price of this elegance is a definite prediction: by the black-box argument~\cite{Schechter:1981bd}, any Majorana mass implies neutrinoless double-beta decay, and the current generation of searches~\cite{Abe:2022} has not seen it. The alternative is to add singlets $\nu_R$, conserve lepton number, and let the neutrinos be Dirac fermions with Yukawa couplings to the Higgs, just like every other SM fermion. This is the minimal extension and it is fully viable; its difficulty is that the Yukawa couplings must be tiny, $y_\nu\simeq3\times10^{-13}$ for $m_\nu=0.05\eV$, some seven orders of magnitude below the electron Yukawa coupling and twelve below the top.

Models of Dirac neutrino masses have therefore concentrated on explaining \emph{why} $y_\nu$ is small. The standard strategies trade the small Yukawa coupling for a small ratio of scales or a small overlap: right-handed neutrinos propagating in extra dimensions acquire an effective coupling suppressed by the volume of the bulk~\cite{Dienes:1998sb,Arkani-Hamed:2000kj}; a second Higgs doublet that couples only to $\nu_R$ can acquire a naturally small vev, so that the neutrino mass is $y\,v'/\sqrt2$ with $v'\ll v$~\cite{Ma:2000cc,Gabriel:2006ns,Davidson:2009ha,Haba:2011nb}; and loop or dark-matter-mediated constructions generate a Dirac mass radiatively~\cite{Farzan:2012sa}. The neutrinophilic doublet scenario deserves a special mention because it is a rare example in which the neutrino mass connects to cosmology and to colliders at once: the extra doublet is light enough to be produced, its couplings to $\nu_R$ control the thermalisation of the right-handed states and hence $\Delta N_{\rm eff}$, and Dirac neutrinos admit a leptogenesis in which equal and opposite asymmetries are stored in $L$ and $\nu_R$~\cite{Dick:1999je,Murayama:2002je}. A recent study analyses these cosmological, leptogenesis and collider properties of the neutrinophilic doublet model together~\cite{Mtskerashvili:2026}. In all of these constructions, however, the smallness of the neutrino mass is attributed to a new small parameter whose own origin is left open.

In this paper we ask a different question. Instead of asking why $y_\nu$ is small in absolute terms, we ask whether its \emph{size and structure} could be tied to those of a Yukawa coupling we already know to be small. The charged-lepton Yukawa matrix is the natural candidate. It spans more than three orders of magnitude between the electron and the tau, it breaks no gauge symmetry, and it is the only source of flavour breaking in the lepton sector of the SM. There is a long tradition of relating Yukawa couplings of different species by symmetry, from the equality of $m_b$ and $m_\tau$ in grand-unified models~\cite{Buras:1977yy,Georgi:1979df} to the spurion treatment of minimal flavour violation~\cite{DAmbrosio:2002ex,Cirigliano:2005ck}, in which a symmetry broken only by known Yukawa matrices controls all flavour-changing effects. The language we use, that of 't~Hooft naturalness~\cite{tHooft:1979bh}, is that a small parameter is technically natural if setting it to zero enhances the symmetry of the theory; the electron Yukawa coupling is exactly such a parameter, and the question becomes whether the neutrino Yukawa coupling can be made proportional to it.

The idea has a transparent effective-field-theory origin. Consider the lepton-number-conserving dimension-six operator
\begin{equation}
 \mathcal O_{\nu e}=\epsilon_{ab}\,(\bar L^a\nu_R)(\bar L^b e_R)+\hc,
 \label{eq:O}
\end{equation}
which contains $(\bar\nu_L\nu_R)(\bar e_Le_R)$. Closing the electron legs into a loop costs a chirality flip, hence a factor of $m_e$, and what is left is a $\bar\nu_L\nu_R$ mass term proportional to $m_e$. The neutrino mass is then tied to the charged-lepton mass,
\begin{equation}
 M_\nu=\kappa\,m_\ell=\kappa\,Y_e\,\frac{v}{\sqrt2},\qquad|\kappa|\ll1,
 \label{eq:goal}
\end{equation}
rather than to $v$ directly. Whether this structure can be made \emph{natural}, in the sense that no symmetry-allowed term spoils it, is the central question, and its answer turns out to be both instructive and sobering.

To realise Eq.~\eqref{eq:O} in a renormalisable theory we introduce a heavy scalar doublet $\Phi$ with Yukawa couplings to both $e_R$ and $\nu_R$. We will show that the couplings of $\Phi$ define, uniquely, an abelian symmetry $U(1)_X$ under which the tree-level neutrino Yukawa coupling and the $H^\dagger\Phi$ mixing are forbidden; but that the same symmetry also forbids the electron Yukawa coupling, which therefore becomes a \emph{spurion}. The result is a selection rule rather than an exact symmetry, and this has consequences that run through the entire paper. In particular, the symmetry fixes the \emph{form} $M_\nu\propto Y_e^*$ but not the coefficient: the overall smallness of the neutrino mass stays in an input $\kappa$, and for natural spurion coefficients the tree-level mixing contribution dominates the loop contribution, so the structure we set out to exploit survives only in a tuned corner of parameter space. We believe that stating this plainly, and quantifying it, is more useful than hiding it.

Along the way we address a series of questions that any such construction must face. How is the Dirac nature of the neutrino protected against lepton-number violation, in particular once a flavon breaks $X$? How is $X$ protected against quantum gravity? What constraints does the structure impose on the flavour of the new couplings, and how do the large leptonic mixing angles fit? How do tree-level charged-lepton flavour violation and cosmological $\Delta N_{\rm eff}$ constrain the allowed parameter space? How stable is the construction against higher-order corrections? And what does the scalar sector look like? The answers, in order, are: gauged $B-L$ with a $Z_3$ remnant for the first, a discrete gauge $Z_N\subset U(1)_X$ for the second, a set of flavour theorems for the third, a $\mu\to3e$ versus $\Delta N_{\rm eff}$ pincer for the fourth, an RG-improved analysis for the fifth, and a nearly inert doublet with symmetry-protected degeneracies and alignment for the last.

The paper is organised as a continuous argument. Section~\ref{sec:sym} derives the symmetry and its spurion consequences and gives a dynamical realization with a flavon. Section~\ref{sec:loop} turns to the neutrino mass itself, compares the tree-level and loop contributions, and makes contact with the neutrinophilic doublet model. Section~\ref{sec:dirac} secures the Dirac nature and the quality of $X$. Section~\ref{sec:flavour} derives the flavour structure and the one-loop $\mu\to e\gamma$ dipole, Sec.~\ref{sec:clfv} analyses the low-energy tree-level cLFV and cosmological $\Delta N_{\rm eff}$ bounds, Sec.~\ref{sec:higher} the higher-order behaviour, and Sec.~\ref{sec:scalar} the scalar sector. Section~\ref{sec:summary} summarises. Notation, conventions, and numerical verification details are collected in Appendices~\ref{app:notation} and~\ref{app:num}.

\section{The symmetry and its spurion selection rules}\label{sec:sym}

We extend the SM by $N_R$ right-handed neutrinos $\nu_R$ and one heavy doublet $\Phi$ with the quantum numbers of the Higgs. Its couplings to leptons are
\begin{align}
 \cL&=\cL_{\rm SM}+i\bar\nu_R\slashed\partial\nu_R+|D_\mu\Phi|^2-V(H,\Phi)\nonumber\\
 &\quad-\big[(Y_e)_{\alpha\beta}\bar L_\alpha He_{R\beta}+(y_E)_{\alpha\beta}\bar L_\alpha\Phi e_{R\beta}\nonumber\\
 &\quad\ +(y_N)_{\alpha i}\,\bar L_\alpha\tilde\Phi\,\nu_{Ri}+\hc\big],
 \label{eq:L}
\end{align}
with $V$ the most general renormalisable gauge-invariant potential, written out in Eq.~\eqref{eq:V} below. The couplings $y_E$ and $y_N$ \emph{define} the role of $\Phi$: it talks to the right-handed electron and to the right-handed neutrino with the same left-handed doublet. In components, $\bar L\tilde\Phi\nu_R=\bar\nu_L\Phi^{0*}\nu_R-\bar e_L\Phi^-\nu_R$ and $\bar L\Phi e_R=\bar\nu_L\Phi^+e_R+\bar e_L\Phi^0e_R$, so the charged component of $\Phi$ mediates a transition between $\nu_R$ and $e_R$, which is the origin of operator~\eqref{eq:O}.

The first question is what symmetry principle could forbid the direct neutrino Yukawa coupling $\bar L\tilde H\nu_R$ while leaving the interactions of $\Phi$ intact. Rather than choosing a symmetry by hand, we can let the interactions choose it: consider all $U(1)$ rephasings of the five multiplets $L,e_R,\nu_R,H,\Phi$ and demand only that $y_E$ and $y_N$ be invariant. The answer is surprisingly rigid.

\begin{keyresult}{Symmetry classification}
The rephasings that leave $y_E$ and $y_N$ invariant form a three-parameter family, generated by hypercharge $Y$, lepton number $L$ and one further charge $X$:
\begin{center}\small
\begin{tabular}{@{}lccccc@{}}
\toprule
 & $L_\alpha$ & $e_R$ & $\nu_R$ & $H$ & $\Phi$\\\midrule
$Y$ & $-\tfrac12$ & $-1$ & $0$ & $+\tfrac12$ & $+\tfrac12$\\
$L$ & $+1$ & $+1$ & $+1$ & $0$ & $0$\\
$X$ & $0$ & $+1$ & $-1$ & $0$ & $-1$\\\bottomrule
\end{tabular}
\end{center}
All other gauge-invariant operators are then charged according to
\begin{align}
 Q[\bar LHe_R]&=q_H-q_\Phi\equiv\varepsilon,\nonumber\\
 Q[\bar L\tilde H\nu_R]&=Q[H^\dagger\Phi]=-\varepsilon.
 \label{eq:charges}
\end{align}
\end{keyresult}

\noindent\emph{Proof.} Invariance of $\bar L\Phi e_R$ and $\bar L\tilde\Phi\nu_R$ requires $-q_L+q_\Phi+q_e=0$ and $-q_L-q_\Phi+q_\nu=0$, i.e.\ $q_e=q_L-q_\Phi$ and $q_\nu=q_L+q_\Phi$, which leaves $(q_L,q_H,q_\Phi)$ free; the three generators above are independent solutions. Then $Q[\bar LHe_R]=-q_L+q_H+q_e=q_H-q_\Phi$, while $Q[\bar L\tilde H\nu_R]=q_\Phi-q_H$ and $Q[H^\dagger\Phi]=q_\Phi-q_H$. $\square$

Let us pause to see what this means, because it contains the conceptual core of the construction. The symmetry $X$ is \emph{derived}, not stipulated: it is the unique non-gauge, non-leptonic $U(1)$ compatible with the interactions of $\Phi$, and the charge assignments $q_e=-q_\nu=-q_\Phi$ are forced. It is exactly what one needs, since it forbids the neutrino Yukawa coupling $\bar L\tilde H\nu_R$, the mass mixing $H^\dagger\Phi$, and therefore a vev for $\Phi$. But Eq.~\eqref{eq:charges} also tells us the price. The operators $\bar LHe_R$ and $\bar L\tilde H\nu_R$ carry opposite $X$ charge, and so do $\bar LHe_R$ and $H^\dagger\Phi$.

\begin{keyresult}{The central tension}
If $\varepsilon=0$ ($q_H=q_\Phi$), then $\bar L\tilde H\nu_R$, $H^\dagger\Phi$ and $\bar LHe_R$ are all invariant and $\Phi$ becomes indistinguishable from $H$. A symmetry that forbids $\bar L\tilde H\nu_R$ and $H^\dagger\Phi$ therefore necessarily forbids the electron Yukawa coupling. $X$ is a symmetry of the Lagrangian only for $Y_e\to0$, and $Y_e$ must be regarded as a spurion of charge $-1$.
\end{keyresult}

This is not a defect to be engineered away; it is the heart of the matter. The observed electron mass is a fact, so $X$ is explicitly broken, and what remains is a \emph{selection rule}: every $X$-odd coupling is allowed, but only in combination with the appropriate power of the spurion $Y_e$. In the sense of 't~Hooft this is technically natural, since setting $Y_e\to0$ restores the symmetry (it is just the usual $e_R$-number symmetry of the SM, extended to $\nu_R$ and $\Phi$). But we should not oversell it. A selection rule guarantees that the forbidden couplings are at most of order $Y_e$ times an $O(1)$ coefficient; it does not guarantee that they are smaller, and as we shall see in Sec.~\ref{sec:loop} this distinction matters a great deal.

The potential is where the selection rule acts most visibly. Writing it in the notation of the Higgs basis~\cite{Haber:2006ue,Branco:2011iw},
\begin{align}
 V&=Y_1H^\dagger H+Y_2\Phi^\dagger\Phi+\big[Y_3H^\dagger\Phi+\hc\big]\nonumber\\
 &\quad+\tfrac12Z_1(H^\dagger H)^2+\tfrac12Z_2(\Phi^\dagger\Phi)^2\nonumber\\
 &\quad+Z_3(H^\dagger H)(\Phi^\dagger\Phi)+Z_4(H^\dagger\Phi)(\Phi^\dagger H)\nonumber\\
 &\quad+\Big\{\tfrac12Z_5(H^\dagger\Phi)^2\nonumber\\
 &\quad+\big[Z_6H^\dagger H+Z_7\Phi^\dagger\Phi\big]H^\dagger\Phi+\hc\Big\},
 \label{eq:V}
\end{align}
the symmetry allows $Y_{1,2}$ and $Z_{1\ldots4}$ unconditionally, whereas $Y_3$, $Z_6$, $Z_7$ and $Z_5$ carry $X$ charge $-1,-1,-1,-2$ and must be accompanied by one or two powers of the spurion. The symmetric part is exactly the potential of the inert doublet~\cite{Deshpande:1977rw,Barbieri:2006dq} with $Z_5=0$, with the $Z_2$ symmetry $\Phi\to-\Phi$ enhanced to a $U(1)$. Table~\ref{tab:spurion} collects the selection rules, including the Majorana mass of $\nu_R$, whose treatment we defer to Sec.~\ref{sec:dirac}.

\begin{table}[t]
\centering\small
\begin{tabular}{@{}lccl@{}}
\toprule
Coupling & $X$ & spurion & scaling\\\midrule
$Y_e$ \ ($\bar LHe_R$) & $+1$ & $\sigma$ & $c_e\,\varepsilon_\sigma$\\
$Y_\nu^{(0)}$ \ ($\bar L\tilde H\nu_R$) & $-1$ & $\sigma^*$ & $c_\nu\,\varepsilon_\sigma^*$\\
$Y_3$ \ ($H^\dagger\Phi$) & $-1$ & $\sigma^*$ & $\propto\varepsilon_\sigma^*$\\
$Z_{6,7}$ & $-1$ & $\sigma^*$ & $\propto\varepsilon_\sigma^*$\\
$Z_5$ & $-2$ & $\sigma^{*2}$ & $\propto\varepsilon_\sigma^{*2}$\\
$M_R$ \ ($\nu_R^TC\nu_R$) & $-2$ & $\sigma^{*2}$ & forbidden (Sec.~\ref{sec:dirac})\\
$y_E,\,y_N,\,Z_{1\ldots4}$ & 0 & --- & unconstrained\\\bottomrule
\end{tabular}
\caption{Selection rules from $U(1)_X$ with the flavon of Eq.~\eqref{eq:flavon}; $\varepsilon_\sigma\equiv\langle\sigma\rangle/\Lambda_F$. The charge $L$ is $0$ for all entries except $M_R$ ($L=+2$).}
\label{tab:spurion}
\end{table}

To give the spurion a dynamical meaning we promote it to a field. Introduce a gauge-singlet complex scalar $\sigma$ with $X=-1$, so that the electron Yukawa coupling arises from a higher-dimensional operator,
\begin{align}
 -\cL&\supset\frac{\sigma}{\Lambda_F}(c_e)_{\alpha\beta}\bar L_\alpha He_{R\beta}+\frac{\sigma^*}{\Lambda_F}(c_\nu)_{\alpha i}\bar L_\alpha\tilde H\nu_{Ri}+\hc,\nonumber\\
 Y_e&=c_e\,\varepsilon_\sigma,\qquad \varepsilon_\sigma=\langle\sigma\rangle/\Lambda_F.
 \label{eq:flavon}
\end{align}
Both terms are invariant; the second is the $X$-odd neutrino Yukawa coupling, allowed with the conjugate spurion, and its coefficient $c_\nu$ is exactly the quantity the symmetry cannot fix. When $\sigma$ acquires a vev, $\sigma=(f+\rho)\,e^{iA/f}/\sqrt2$, the spontaneous breaking of $U(1)_X$ leaves a massless Nambu--Goldstone boson $A$, a familon~\cite{Wilczek:1982rv,Reiss:1982sq,Gelmini:1982zz}, with derivative couplings $\partial_\mu A\,J_X^\mu/f$ to the $X$ current $J_X^\mu=\bar e_R\gamma^\mu e_R-\bar\nu_R\gamma^\mu\nu_R-i\Phi^\dagger\overleftrightarrow D^\mu\Phi$. Because $X$ has a mixed anomaly with hypercharge, $\mathcal A_{XYY}=-N_g|X_{e_R}|Y_{e_R}^2=-N_g$, the familon also couples to two photons; this anomaly is with the abelian group only, which has no instantons, so it does not induce non-perturbative breaking of $X$, exactly as for $e_R$-number in the SM. The two scales are related by $\Lambda_F=f/(\sqrt2\,\varepsilon_\sigma)$ with $\varepsilon_\sigma\sim y_e/c_e\sim3\times10^{-6}/c_e$, so a flavon decay constant of $f\sim10^{9}\GeV$ places the flavour scale at $\Lambda_F\sim10^{14}\GeV$ for $c_e=O(1)$.

\section{The neutrino mass: tree-level mixing against the loop}
\label{sec:loop}

Having established what the symmetry allows, we turn to what it produces. The most direct way to see operator~\eqref{eq:O} emerge is to integrate out $\Phi$ at tree level. Defining $K_b=(y_E)_{\alpha\beta}\bar L_{\alpha b}e_{R\beta}+(y_N)^*_{\alpha i}\,\epsilon^{cb}\,\bar\nu_{Ri}L_{\alpha c}$, Eq.~\eqref{eq:L} contains $-M^2\Phi^\dagger\Phi-\Phi_bK_b-\Phi_b^*K_b^\dagger$ with $M^2\equiv Y_2$. At momenta far below $M$ the equation of motion gives $\Phi_b=-K_b^\dagger/M^2$, hence $\cL_{\rm eff}=M^{-2}K_b^\dagger K_b$, whose cross term is
\begin{equation}
 \cL_{\rm eff}\supset\frac{(y_N)_{\alpha i}(y_E)_{\alpha'\beta}}{M^2}\,\epsilon^{ab}(\bar L_{\alpha a}\nu_{Ri})(\bar L_{\alpha'b}e_{R\beta})+\hc
 \label{eq:Leff}
\end{equation}
This is operator~\eqref{eq:O} with $C/\Lambda^2=y_Ny_E/M^2$; the remaining terms, proportional to $|y_E|^2$ and $|y_N|^2$, are the usual four-fermion interactions of a heavy scalar doublet.

A subtlety must be settled before we compute loops, because it determines which effects are physical. Since $H$ and $\Phi$ have identical gauge quantum numbers, the field redefinition $\Phi\to\Phi+\theta H$ shifts the Yukawa couplings, $Y_e\to Y_e+\theta y_E$ and $Y_\nu\to Y_\nu+\theta^*y_N$, together with the kinetic and potential parameters. Physical masses cannot depend on this choice.

\begin{keyresult}{Basis independence of the Yukawa coupling}
With $\langle H^0\rangle=v/\sqrt2$ and $\langle\Phi^0\rangle=v_\Phi/\sqrt2$, the Dirac masses are $m_\nu=(Y_\nu v+y_Nv_\Phi)/\sqrt2$ and $m_\ell=(Y_ev+y_Ev_\Phi)/\sqrt2$, and the ratio
\begin{equation}
 \kappa=\frac{m_\nu}{m_\ell}=\frac{Y_\nu^{\rm HB}}{Y_e^{\rm HB}},\quad Y_{\nu,e}^{\rm HB}\equiv Y_{\nu,e}+\frac{v_\Phi}{v}\,y_{N,E},
\end{equation}
is independent of the basis; $Y^{\rm HB}$ are the Yukawa couplings in the Higgs basis, in which only $H$ has a vev.
\end{keyresult}

The practical consequence is a cancellation that is easy to miss. The lepton loop generates a kinetic mixing $\propto\Tr(Y_e^\dagger y_E)\,\partial H^\dagger\partial\Phi$ and, in the canonical basis, a mass mixing $Y_3\propto M^2\Tr(Y_e^\dagger y_E)\ln(\Lambda/M)$. Naively the latter induces a vev $v_\Phi$ and hence a neutrino mass $\propto y_NY_3/M^2$, enhanced by a logarithm. But such effects can be removed by the redefinition above: the induced-vev term is exactly cancelled by the wave-function term $\propto y_N\Tr(Y_e^\dagger y_E)$ in the $\beta$-function of $Y_\nu$~\cite{Machacek:1983tz}. Only the one-particle-irreducible vertex survives.

\begin{figure}[t]
\centering
\begin{tikzpicture}[scale=0.62,
 f/.style={thick,postaction={decorate},decoration={markings,mark=at position 0.55 with {\arrow{>}}}}]
 \draw[f] (0,0)--(1.6,0); \draw[f] (1.6,0)--(2.6,0); \draw[f] (3.4,0)--(4.4,0); \draw[f] (4.4,0)--(6,0);
 \draw[thick] (2.6,0)--(3.4,0);
 \draw[thick] (2.9,0.13)--(3.1,-0.13); \draw[thick] (2.9,-0.13)--(3.1,0.13);
 \draw[thick,dashed] (1.6,0) to[bend left=70,looseness=1.5] (4.4,0);
 \node[below] at (0.4,0) {\small$\nu_{Ri}$}; \node[below] at (5.6,0) {\small$\nu_{L\alpha}$};
 \node[below] at (2.1,0) {\small$e_{L\beta}$}; \node[below] at (3.9,0) {\small$e_{R\beta}$};
 \node[below] at (3.0,-0.2) {\small$m_\beta$}; \node[above] at (3.0,1.5) {\small$\Phi^\pm$};
 \node[below] at (1.6,-0.35) {\small$y_N$}; \node[below] at (4.4,-0.35) {\small$y_E$};
\end{tikzpicture}
\caption{One-loop contribution to the Dirac mass.}
\label{fig:loop}
\end{figure}
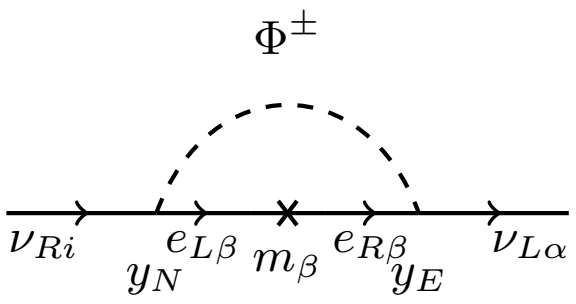

That vertex is the diagram of Fig.~\ref{fig:loop}: a charged $\Phi^\pm$ and a charged lepton in the loop, with the chirality flip supplied by the lepton mass. In the unbroken phase the mass insertion is the electron Yukawa vertex with an external Higgs leg. It gives
\begin{align}
 (M_\nu)_{\alpha i}&=\frac{1}{16\pi^2}\sum_\beta(y_E)_{\alpha\beta}\,m_\beta\,(y_N)_{\beta i}\,B_0(0;M^2,m_\beta^2),\nonumber\\
 B_0&\to\Delta_\epsilon+1-\ln\frac{M^2}{\mu^2}\quad(m_\beta\ll M).
 \label{eq:B0}
\end{align}

The divergence $\Delta_\epsilon$ is not a pathology but a message: it renormalises the dimension-four Yukawa coupling $Y_\nu$, which the symmetry cannot forbid (it is merely $\propto Y_e^*$). In the unbroken phase it is the triangle with $L$, $e_R$ and $\Phi$ in the loop and an external $H$, and it gives
\begin{equation}
 16\pi^2\frac{dY_\nu}{d\ln\mu}\supset-2\,y_E\,Y_e^\dagger\,y_N\qquad(\mu>M),
 \label{eq:RG}
\end{equation}
the sign following from the $SU(2)$ contraction with the charged component of $\tilde\Phi$. Matching at $\mu=M$ with the boundary condition $Y_\nu(\LUV)=Y_\nu^{(0)}$, and adding the tree-level mixing contribution of the basis-independence statement, we obtain
\begin{equation}
 \boxed{M_\nu=\frac{v}{\sqrt2}\Big[Y_\nu^{(0)}+\theta_\Phi\,y_N\Big]+\frac{\mathcal L_\Lambda}{16\pi^2}\,y_E\,m_\ell\,y_N}
 \label{eq:main}
\end{equation}
with $\mathcal L_\Lambda\equiv\ln(\LUV^2/M^2)+1$, an $O(1)$ scheme-dependent constant in the $+1$, and $\theta_\Phi\equiv v_\Phi/v$. The latter follows from stationarity of the potential in the $\Phi^0$ direction, $\partial V/\partial\Phi^{0*}=0$, which gives $m_{\Phi^0}^2v_\Phi+(Y_3^*+\tfrac12Z_6^*v^2)v=0$, i.e.
\begin{equation}
 \theta_\Phi=-\frac{Y_3+\tfrac12Z_6v^2}{m_{\Phi^0}^2},\quad m_{\Phi^0}^2=M^2+\tfrac12(Z_3+Z_4)v^2,
 \label{eq:thetaPhi}
\end{equation}
where we take the spurions real (for complex couplings $Y_3,Z_6$ are replaced by their conjugates) and $\tfrac12Z_6v^2$ is the contribution of $Z_6(H^\dagger H)H^\dagger\Phi$ at $\langle H^\dagger H\rangle=v^2/2$. By the selection rules, $Y_\nu^{(0)}$ and $\theta_\Phi$ are both $\propto\varepsilon_\sigma^*\sim Y_e$.

It is worth being clear about what Eq.~\eqref{eq:main} does and does not say. The framework predicts the \emph{form} $M_\nu\propto Y_e^*\times(\text{flavour matrices of }\Phi)$ and hence the flavour structure analysed in Sec.~\ref{sec:flavour}. It does not predict $\kappa$. In the special case $Y_\nu^{(0)}=\theta_\Phi=0$ only the loop term survives and $\kappa=\mathcal L_\Lambda y_Ey_N/16\pi^2$; for example $y_Ey_N\mathcal L_\Lambda\simeq4.4\times10^{-9}$ for $\tau$ dominance and $m_\nu=0.05\eV$, which reduces, but does not remove, the hierarchy.

The question of which term in Eq.~\eqref{eq:main} actually dominates is the most consequential one in the paper, and it deserves a concrete model. The electron Yukawa coupling itself can arise from a vector-like lepton $E$ (singlet, $Y=-1$, $X=0$) of mass $M_E=\Lambda_F$,
\begin{align}
 -\cL_E&=M_E\bar E_LE_R+\lambda_E\,\bar LHE_R+\lambda_\sigma\,\sigma\,\bar E_Le_R+\hc,\nonumber\\
 Y_e&=\lambda_E\lambda_\sigma\,\langle\sigma\rangle/M_E.
 \label{eq:messenger}
\end{align}
All three couplings involve $\sigma$ and none involves $\sigma^*$. Because $\bar E_L\nu_R$ is forbidden by hypercharge, no messenger can mediate $\bar L\tilde H\nu_R\,\sigma^*$ at tree level, so $c_\nu=0$ at $\Lambda_F$. This looks promising but it is not enough: the tree-level mixing term $\tfrac{v}{\sqrt2}\theta_\Phi y_N$ in Eq.~\eqref{eq:main} depends on the $X$-odd scalar couplings $Y_3$ and $Z_{6,7}$, which the fermionic messenger content does not constrain. Worse, the $X$-invariant dimension-five coupling $(\lambda'/M_E)\,\sigma^*\bar L\Phi E_R$ is allowed. Together with the $\lambda_E$ vertex it generates a one-loop $H^\dagger\!\to\!\Phi$ two-point function with $L$ and $E_R$ in the loop and one vertex carrying the flavon vev, $\lambda'_{\rm eff}=\lambda'\varepsilon_\sigma^*$. Both fermion lines preserve chirality, so the loop $\int d^4k\,k^2/[k^2(k^2-M_E^2)]$ is dominated by the heavy scale:
\begin{equation}
 Y_3^{\rm thr}\sim\frac{\lambda_E\lambda'\,\varepsilon_\sigma^*}{16\pi^2}\,M_E^2\Big[\ln\frac{\Lambda^2}{M_E^2}+1\Big]\times O(1).
 \label{eq:Y3thr}
\end{equation}
Its contribution to the mass, $\kappa_{\lambda'}=y_NY_3^{\rm thr}/(M^2Y_e)$, is enhanced over the loop term by $M_E^2/M^2$, which is $10^{22}$ for $M=1\TeV$ and $M_E=10^{14}\GeV$; keeping it subdominant demands $\lambda_E\lambda'\lesssim c_e\mathcal L_\Lambda y_EM^2/M_E^2\sim3\times10^{-24}$ for $c_e=1$, $\mathcal L_\Lambda\simeq30$ and $y_E=10^{-3}$, which is effectively $\lambda'=0$. No symmetry enforces that.

The same conclusion follows from the spurion rules alone. The natural size of the $X$-odd scalar couplings is $Y_3=a_3\varepsilon_\sigma^*M^2$ and $Z_6=a_6\varepsilon_\sigma^*$ with $a_{3,6}=O(1)$, unless the ultraviolet completion suppresses them. Then $\theta_\Phi\simeq-a_3\varepsilon_\sigma^*$ for $M^2\gg v^2$, and with $Y_e=c_e\varepsilon_\sigma$ (real spurions),
\begin{equation}
 |\kappa_\theta|=\frac{|y_N\theta_\Phi|}{|Y_e|}\simeq\frac{|a_3|}{|c_e|}|y_N|,\quad
 \frac{\kappa_\theta}{\kappa_{\rm loop}}\simeq\frac{16\pi^2a_3}{c_e\,\mathcal L_\Lambda\,y_E}.
 \label{eq:ratio}
\end{equation}
For $y_E\lesssim10^{-2}$ and $\mathcal L_\Lambda\sim5$--$30$ the ratio is $10^{3}$--$10^{4}$ unless $a_3\lesssim c_e\mathcal L_\Lambda y_E/16\pi^2\sim10^{-6}$--$10^{-4}$. Two regimes follow, and we label them for later reference.

\emph{Benchmark G (generic coefficients).} The tree-level induced-vev term dominates, $M_\nu\simeq(v/\sqrt2)\theta_\Phi y_N$ with $\theta_\Phi\propto\varepsilon_\sigma^*$ a flavour-blind scalar. The neutrino mass is tied to the charged-lepton scale only through the overall factor $\varepsilon_\sigma$: $m_\nu\sim(a_3/c_e)y_Nm_\ell$, so a single coupling $y_N\sim10^{-7}$ replaces $y_\nu\sim10^{-13}$ (for $m_\nu=0.05\eV$ and $m_\ell=m_e$), and the flavour structure of $M_\nu$ is that of $y_N$ alone; the lepton-mass hierarchy of Sec.~\ref{sec:flavour} is absent. Remarkably, this benchmark predicts
\begin{equation}
 v'=\theta_\Phi v\simeq-\frac{a_3}{c_e}\,y_e\,v\simeq-0.71\,\frac{a_3}{c_e}\MeV,
 \label{eq:vprime_pred}
\end{equation}
for $v=246\GeV$ and $y_e\simeq2.9\times10^{-6}$, placing $v'$ directly inside the $\MeV$ ``triple point'' ($v'\sim0.4$--$1.4\MeV$, $M\le165\GeV$) of the neutrinophilic two-Higgs-doublet model~\cite{Mtskerashvili:2026}. Unlike the minimal $\nu$2HDM, however, $\Phi$ here also couples to $e_R$ through $y_E$, opening the decay channel $H^\pm\to\nu_L e_R$ with width $\Gamma_E=(M/16\pi)\Tr(y_E^\dagger y_E)$ and neutral decays $\Phi^0\to\ell^+\ell'^-$. At the triple-point benchmark ($M\simeq110\GeV$, $c\tau_{H^\pm}\simeq1.2\,$cm), preserving the centimetre-scale displaced-vertex island requires $\Gamma_E\lesssim\Gamma_\nu+\Gamma_{\rm mix}$, i.e.\ $|y_E|\lesssim\mathcal O(10^{-7})$; for larger $|y_E|$ the charged scalar decays promptly into $\ell^\pm+\mathrm{MET}$ and the neutral states yield dilepton/cLFV signatures.

\emph{Benchmark C0 ($Y_\nu^{(0)}=\theta_\Phi=0$).} The loop term alone remains and the flavour theorems of Sec.~\ref{sec:flavour} describe $M_\nu$. This needs $a_{3,6}\lesssim10^{-6}$--$10^{-4}$ and $\lambda'$ as above, a suppression we cannot motivate by a symmetry or by the messenger content. C0 is therefore a tuned corner of the framework. In the intermediate regime $\kappa_\theta\sim\kappa_{\rm loop}$ the two flavour structures add. The selection rule itself is robust in all regimes; the lepton-mass structure of the flavour predictions is not.

\section{Securing the Dirac nature and the quality of $X$}
\label{sec:dirac}

Everything above assumed that the neutrinos are Dirac, and that lepton number forbids the Majorana mass $M_R\,\nu_R^TC\nu_R$. In the SM this is automatic, because lepton number is an accidental symmetry; here it is not. Once the flavon is present, $X$ itself permits the dimension-five operator $(\sigma^{*2}/\Lambda_F)\,\nu_R^TC\nu_R$ (Table~\ref{tab:spurion}), which gives a Majorana mass $M_R\sim\varepsilon_\sigma f$. For $f\gtrsim10^{9}\GeV$ this is incompatible with Dirac neutrinos. Lepton number must therefore be protected independently, and a global $U(1)_L$ is precisely the kind of symmetry that quantum gravity is expected to violate. We prefer a completion in which the protection is a gauge symmetry.

The natural candidate is gauged $B-L$, with charge $-1$ for $L,e_R,\nu_R$, $+\tfrac13$ for quarks, and $0$ for $H,\Phi,\sigma$, so that Eq.~\eqref{eq:L} is invariant. With three $\nu_R$ the theory is free of gauge and gravitational anomalies. Breaking $B-L$ by a scalar $S$ of charge $+3$~\cite{Ma:2015mjd} leaves a discrete $Z_3$, under which $\nu_R^TC\nu_R$ has charge $-2\equiv1\bmod3$ and is forbidden to \emph{all orders and all operator dimensions}: an operator $S^n\nu_R^TC\nu_R$ is invariant only for $3n=2$, which is impossible. The Weinberg operator~\cite{Weinberg:1979sa} $LLHH$, of charge $-2$, is likewise forbidden, so the neutrinos are Dirac. Because the remnant is a discrete \emph{gauge} symmetry, it escapes the quantum-gravity objections against global symmetries~\cite{Kallosh:1995hi,Banks:2010zn,Krauss:1988zc}. The cost is a $Z'$ and the sector breaking $B-L$, whose phenomenology we do not address; we require only their theoretical consistency, anomaly freedom, shown above. A global $U(1)_L$ remains consistent at the level of the Lagrangian and is what we use when the gauge option is not specified.

The same question arises for $X$ itself. As a global symmetry it is anomalous with respect to hypercharge and may be violated by Planck-suppressed operators; the danger is an $X$-violating tree-level $\bar L\tilde H\nu_R$ without any spurion suppression. The usual analogy is the axion-quality problem, but it is imperfect: unlike the axion, $\sigma$ has no shift symmetry protecting the couplings of $\Phi$, $H$ and $\nu_R$, so we do not rely on an accidental protection. Instead we take $X$ to be a \emph{discrete gauge symmetry} $Z_N\subset U(1)_X$, obtained by Higgsing a $U(1)$ with charge-$N$ scalars, with $\sigma$ of charge $-1$. An operator of $X$-charge $q$ is then allowed when multiplied by $\sigma^a\sigma^{*b}$ with $q-a+b\equiv0\bmod N$. For $\bar L\tilde H\nu_R$ ($q=-1$) the ``wrong-spurion'' structure $\sigma^{N-1}$ gives $y_\nu^{\rm viol}\sim c\,\varepsilon_\sigma^{N-1}$, of dimension $4+(N-1)$, so no dimension-five operator is allowed for $N\ge3$. For $N=4$ one has $y_\nu^{\rm viol}\sim3\times10^{-17}c$, negligible against $3\times10^{-13}$, whereas $N=3$ would allow $c\,\varepsilon_\sigma^2\sim10^{-11}c$ and is excluded.

Discrete anomalies restrict the choice further. The mixed anomaly with $U(1)_Y^2$ is $\mathcal A=\sum_fX_fY_f^2$ over all left-handed Weyl fermions: quarks and $L$ have $X=0$, $\nu_R$ has $Y=0$, and the scalars $\Phi$ and $\sigma$ do not contribute to the fermionic anomaly, so only the $e_R$ term survives, $|\mathcal A|=N_g|X_{e_R}|Y_{e_R}^2=3$ with $Y(e_R)=-1$. The standard criterion for even $N$~\cite{Ibanez:1991hv} is $\mathcal A\equiv0\bmod N/2$, which is met by $N=6$, the minimal choice satisfying both requirements; the cubic and gravitational discrete anomalies vanish because $\sum X=\sum X^3=0$ for $N_R=3$. The caveat is that anomaly criteria depend on charge normalisation and can be relaxed by Green--Schwarz terms or additional states.

One more cosmological remark is needed. The spontaneous breaking of $Z_N$ by $\sigma$ produces domain walls~\cite{Zeldovich:1974uw,Kibble:1976sj} unless it occurs before inflation and the symmetry is not restored afterwards, which requires $T_{\rm rh}\lesssim f$ and $H_{\rm inf}/2\pi\lesssim f$. For $f=10^{9}\GeV$ this means $H_{\rm inf}\lesssim6\times10^{9}\GeV$ (tensor-to-scalar ratio $r\lesssim10^{-9}$). Since $\Lambda_F=f/\sqrt2\varepsilon_\sigma$ allows larger $f$, the condition relaxes proportionally ($H_{\rm inf}\lesssim6\times10^{12}\GeV$, $r\lesssim6\times10^{-4}$, for $f=10^{12}\GeV$), and inflation at the maximal allowed scale $H_{\rm inf}\sim5\times10^{13}\GeV$ (the current bound is $r<0.036$~\cite{BICEP:2021xfz}) requires $f\gtrsim10^{13}\GeV$.

\section{Flavour structure}
\label{sec:flavour}

We now turn to the flavour structure of the loop contribution, which is where the model makes its most specific statements. In the charged-lepton mass basis, the loop term of Eq.~\eqref{eq:main} reads
\begin{equation}
 \widetilde M\equiv\frac{16\pi^2}{\mathcal L_\Lambda}M_\nu=y_E\,D\,y_N,\quad D=\mathrm{diag}(m_e,m_\mu,m_\tau),
 \label{eq:Mnu}
\end{equation}
with $y_E\in\mathbb C^{3\times3}$ and $y_N\in\mathbb C^{3\times N_R}$. The index of $y_N$ that contracts with $D$ is the charged-lepton flavour running in the loop, while the first index of $y_E$ is the external $\nu_L$ flavour. We stress that the results of this section describe the loop term: by Eq.~\eqref{eq:ratio} they govern $M_\nu$ when the loop dominates (benchmark C0) or is comparable to the tree-level term, and not in benchmark G. Singular values are ordered decreasingly and denoted $s_k$; $c(\cdot)=s_{\max}/s_{\min}$ is a condition number and $d_k=(m_\tau,m_\mu,m_e)$.

We work here with arbitrary $N_R$, as the singular-value bounds below hold for every $N_R\ge2$. The anomaly-free gauged $B-L$ completion of Sec.~\ref{sec:dirac}, and the statements $\sum X=\sum X^{3}=0$ used there, require $N_R=3$; an $N_R=2$ realization is to be understood as that $B-L$ theory with one decoupled, chiral-spectator right-handed neutrino whose column in $y_N$ vanishes (leaving it decoupled and massless), which leaves the flavour theorems of this section unchanged.

\begin{keyresult}{Hierarchy transfer}
Let $y_E$ be invertible. For $N_R\ge3$ and $y_N$ of full row rank,
\begin{equation}
 s_3(y_E)\,s_3(y_N)\,d_k\le s_k(\widetilde M)\le s_1(y_E)\,s_1(y_N)\,d_k,
\end{equation}
for $k=1,2,3$, where $s_3(y_N)$ is the smallest non-zero singular value of $y_N$. Equivalently $m_{\nu,k}/m_{\nu,j}=(d_k/d_j)\rho_{kj}$ with $1/(c_Ec_N)\le\rho_{kj}\le c_Ec_N$. For $N_R=2$ the lightest state is massless and, for $k=1,2$, $s_3(y_E)\,s_2(y_N)\,d_{k+1}\le s_k(\widetilde M)\le s_1(y_E)\,s_1(y_N)\,d_k$.
\end{keyresult}

\noindent\emph{Proof.} For square $A$, $s_n(A)s_k(B)\le s_k(AB)\le s_1(A)s_k(B)$~\cite{Horn:1991}. For the rectangular factor use $s_3(y_N)^2\mathbb 1\le y_Ny_N^\dagger\le s_1(y_N)^2\mathbb 1$ and Weyl monotonicity. For $N_R=2$, $y_N$ maps into a two-dimensional subspace of $\mathbb C^3$, and by Cauchy interlacing the singular values of $D$ restricted to it satisfy $d_{k+1}\le s_k\le d_k$. $\square$

We checked the bounds on $8\times10^3$ random draws for each of $N_R=2,3,4$ without a single violation (Appendix~\ref{app:num}), and the typical spectrum is nearly independent of $N_R$: for couplings with moduli log-uniform in $[1/3,3]$ the median of $m_2/m_3$ is $0.028,\ 0.037,\ 0.039$ and $P(m_2/m_3\ge0.17)=3.1\%,\ 3.3\%,\ 2.4\%$ for $N_R=2,3,4$. The physical content is immediate. For normal ordering the observed masses~\cite{Esteban:2024eli,ParticleDataGroup:2024cfk} satisfy $m_2/m_3\ge\sqrt{\Delta m^2_{21}/\Delta m^2_{31}}\simeq0.17$, to be compared with $m_\mu/m_\tau\simeq0.060$, which requires $c(y_E)c(y_N)\gtrsim2.9$. Inverted ordering needs $m_2/m_1\simeq1$ and therefore $c(y_E)c(y_N)\gtrsim17$. The lightest mass obeys $m_{\rm lightest}/m_{\rm heaviest}\le2.9\times10^{-4}\,c_Ec_N$. Thus well-conditioned, flavour-democratic couplings of $\Phi$ yield a hierarchical normal-ordered spectrum with a nearly massless lightest state, whereas inverted ordering demands a strongly hierarchical coupling structure.

The mixing matrix obeys an even more concrete statement. Order the charged-lepton flavours by decreasing mass, $(\tau,\mu,e)$, write $D'=\mathrm{diag}(m_\tau,m_\mu,m_e)$, take $y_E'$ with correspondingly reordered columns and its QR decomposition $y_E'=QR$ ($Q$ unitary, $R$ upper triangular), and let $G'=y_N'y_N'^\dagger$ and $B=RD'G'D'R^\dagger$.

\begin{keyresult}{Mixing geometry}
The left singular vectors of $\widetilde M$, i.e.\ the PMNS matrix in the charged-lepton mass basis, are $U_{\rm PMNS}=Q\,W$ with $W=\mathbb 1+O(\xi)$, where
\begin{equation}
 \xi=\max_i\sqrt{B_{i+1,i+1}/B_{ii}}.
\end{equation}
\end{keyresult}

\noindent\emph{Proof.} $\widetilde M\widetilde M^\dagger=QBQ^\dagger$, so $U_{\rm PMNS}=QW$ with $W$ diagonalising $B$. Since $R$ is upper triangular, $B_{ii}\simeq|R_{ii}|^2d_i^2G'_{ii}$ is hierarchically ordered when $\xi\ll1$, and $|B_{ij}|\le\sqrt{B_{ii}B_{jj}}$ by Cauchy--Schwarz; by the Davis--Kahan theorem~\cite{Davis:1970} the rotation between neighbouring levels is bounded by $O(\sqrt{B_{i+1,i+1}/B_{ii}})$. $\square$

Geometrically, the PMNS columns are the Gram--Schmidt orthonormalisation of the coupling vectors $u_\beta=(y_E)_{\cdot\beta}$ of $\Phi\,e_{R\beta}$ in $\nu_L$-flavour space, taken in the order $\tau,\mu,e$. In particular $|(y_E)_{\alpha\tau}|/|u_\tau|=|U_{\alpha3}|(1+O(\xi))$, so that $|(y_E)_{\mu\tau}/(y_E)_{\tau\tau}|\simeq\tan\theta_{23}$ and $|(y_E)_{e\tau}/(y_E)_{\tau\tau}|\simeq|U_{e3}|/|U_{\tau3}|\sim0.2$: the large atmospheric angle is the statement that $\Phi$ couples the $\tau$ lepton about equally to $\nu_\mu$ and $\nu_\tau$. The criterion $\xi\ll1$ can be evaluated \emph{a priori} for any given couplings, and Table~\ref{tab:qrscan} shows how well it predicts the actual deviation. In every scenario we scanned, including nearly parallel columns of $y_E$, nearly degenerate singular values and strongly hierarchical $y_N$, the deviation stays below $0.85\,\xi$ at the 95th percentile, so the approximation holds when $\xi\ll1$ and fails, as it should, precisely when the rows of $y_N$ compensate the charged-lepton hierarchy.

\begin{table*}[t]
\centering\small
\begin{tabular}{@{}lccccc@{}}
\toprule
scenario & med.\ dev. & 95\% dev. & $P(\mathrm{dev}>0.2)$ & med.\ $\xi$ & 95\% of dev$/\xi$\\\midrule
all entries $O(1)$ (log-uniform $[\tfrac13,3]$) & 0.014 & 0.067 & 0.002 & 0.046 & 0.68\\
$y_E$ columns nearly parallel (10\% spread) & 0.003 & 0.010 & 0 & 0.008 & 0.77\\
$y_E\approx$ unitary (degenerate singular values) & 0.018 & 0.062 & 0 & 0.060 & 0.65\\
all entries log-uniform $[0.1,10]$ & 0.016 & 0.338 & 0.088 & 0.058 & 0.83\\
$y_N$ rows spread by $10^{\pm2}$ & 0.065 & 0.644 & 0.337 & 0.204 & 0.74\\
$y_N$ rows $\propto m_\beta^{-1}$ (compensating) & 0.414 & 0.734 & 0.881 & 0.974 & 0.73\\
$y_N$ rows $\propto m_\beta^{-2}$ (compensating) & 0.485 & 0.765 & 0.942 & 1.669 & 0.60\\\bottomrule
\end{tabular}
\caption{Accuracy of $U_{\rm PMNS}\simeq Q$ ($6\times10^3$ draws per scenario): deviation $\max_{\alpha k}\big||U_{\alpha k}|-|Q_{\alpha k}|\big|$ and its ratio to $\xi$.}
\label{tab:qrscan}
\end{table*}

This leads to the most restrictive flavour statement of the paper. A tempting simplification would be to make the couplings of $\Phi$ \emph{aligned} with the charged-lepton Yukawa matrix, $y_E=\varsigma Y_e$, which also kills flavour-changing neutral currents at tree level, as in the aligned two-Higgs-doublet model~\cite{Pich:2009sp}. It does not work.

\begin{keyresult}{Alignment obstruction}
Let $y_E=\mathrm{diag}(r_e,r_\mu,r_\tau)$ be diagonal in the charged-lepton mass basis, $G=y_Ny_N^\dagger$, and $h_\alpha\equiv r_\alpha^2m_\alpha^2G_{\alpha\alpha}$. The mixing angle between flavours $\alpha,\alpha'$ with $h_{\alpha'}<h_\alpha$ satisfies
\begin{equation}
 \theta_{\alpha\alpha'}\lesssim\sqrt{\frac{h_{\alpha'}}{h_\alpha}}=\frac{r_{\alpha'}m_{\alpha'}\sqrt{G_{\alpha'\alpha'}}}{r_\alpha m_\alpha\sqrt{G_{\alpha\alpha}}}.
\end{equation}
If moreover $y_E=\varsigma Y_e$ and $y_N$ has $O(1)$ rows (polynomial in the spurions), then $\theta_{\mu\tau}\lesssim(m_\mu/m_\tau)^2\simeq3.5\times10^{-3}$ and $\theta_{e\tau}\lesssim(m_e/m_\tau)^2\simeq8\times10^{-8}$.
\end{keyresult}

\noindent\emph{Proof.} $(\widetilde M\widetilde M^\dagger)_{\alpha\alpha'}=r_\alpha r_{\alpha'}m_\alpha m_{\alpha'}G_{\alpha\alpha'}$ and $|G_{\alpha\alpha'}|\le\sqrt{G_{\alpha\alpha}G_{\alpha'\alpha'}}$, so $|(\widetilde M\widetilde M^\dagger)_{\alpha\alpha'}|\le\sqrt{h_\alpha h_{\alpha'}}$ and the $2\times2$ rotation obeys $\tan2\theta\le2\sqrt{h_\alpha h_{\alpha'}}/(h_\alpha-h_{\alpha'})$. $\square$

The reason is intuitive. With aligned couplings the neutrino mass matrix inherits \emph{two} powers of the charged-lepton hierarchy, one from $D$ and one from $y_E$, and the mixing between $\mu$ and $\tau$ is suppressed by their ratio squared. Rescuing large angles would require the rows of $y_N$ to scale as $m_\beta^{-2}$: $\sqrt{G_{\mu\mu}/G_{\tau\tau}}\gtrsim(m_\tau/m_\mu)^2\approx2.8\times10^2$ and $\sqrt{G_{ee}/G_{\tau\tau}}\gtrsim(m_\tau/m_e)^2\approx1.2\times10^7$. But inverse powers of $Y_e$ are not analytic at $Y_e\to0$, where $X$ is restored, and cannot arise in a spurion expansion. We conclude that the $\Phi\,e_R$ couplings cannot be diagonal and aligned: \emph{off-diagonal $y_E$ in the charged-lepton mass basis is a structural requirement of the model}.

The same logic excludes the most common flavour symmetry. A Froggatt--Nielsen~\cite{Froggatt:1978nt} $U(1)_F$ with universal $L_\alpha$ charges and hierarchical $e_{R\beta}$ charges generates $Y_e$ and $y_E$ with the same column scaling, because the charge of $e_{R\beta}$ enters every coupling of $e_{R\beta}$ regardless of the scalar. Table~\ref{tab:flavmc} shows the consequence: this aligned structure predicts $m_{\nu,k}\propto m_{\ell,k}^2$ and $m_2/m_3\simeq(m_\mu/m_\tau)^2$, a factor $\sim50$ below the observed lower bound, and $P(m_2/m_3\ge0.17)<5\times10^{-5}$. A Froggatt--Nielsen symmetry acting on $e_R$ is therefore not viable here. The preferred structure is democratic in magnitude for $\Phi$ and hierarchical for $H$, which a discrete symmetry could enforce: let $L_\alpha$ and $e_{R\beta}$ transform by the same cyclic permutation ($Z_3$), with the diagonal hierarchical $Y_e$ as the only breaking spurion; $y_E$ is then circulant, with equal-norm columns. Even so, democratic anarchic couplings give $m_2/m_3\ge0.17$ with probability only $\sim3\%$, so the data favour mildly hierarchical couplings with $c_Ec_N\sim3$--$6$, a modest requirement.

\begin{table}[t]
\centering\small
\begin{tabular}{@{}lccc@{}}
\toprule
$\varrho_\beta$ & med.\ $m_2/m_3$ & $P(\ge0.17)$ & med.\ $m_1/m_3$\\\midrule
flat & $0.036$ & $2.9\times10^{-2}$ & $7\times10^{-5}$\\
$\propto\sqrt{m_\beta}$ & $0.009$ & $2\times10^{-4}$ & $1\times10^{-6}$\\
$\propto m_\beta$ (FN) & $0.002$ & $<5\times10^{-5}$ & $2\times10^{-8}$\\\bottomrule
\end{tabular}
\caption{Spectrum from random $\Phi$ couplings with column scaling $|(y_E)_{\alpha\beta}|\propto\varrho_\beta$ ($2\times10^4$ draws each; $y_N$ anarchic). The 68\% ranges for $m_2/m_3$ are $[0.015,0.083]$, $[0.004,0.021]$, $[0.001,0.005]$. Inverted ordering never occurs.}
\label{tab:flavmc}
\end{table}

Because $y_E$ is necessarily off-diagonal, $\Phi$ induces one-loop radiative charged-lepton flavour violation. In Eq.~\eqref{eq:L}, however, $\Phi^0$ couples exclusively to $\bar e_L e_R$ ($y_E$) and $\Phi^{0*}$ to $\bar e_R e_L$ ($y_E^\dagger$). Consequently, the internal $m_\tau$-chirality-flip $\Phi^0$ loop requires a $\langle\Phi^0\Phi^0\rangle=\frac12(\Delta_S-\Delta_A)\propto m_S^2-m_A^2=Z_5v^2\propto\varepsilon_\sigma^{*2}\sim10^{-11}$ propagator insertion and therefore \emph{vanishes} in the $Z_5\to0$ limit. The surviving one-loop $\mu\to e\gamma$ amplitude~\cite{Lavoura:2003xp,Hisano:1995cp} receives three distinct contributions:
\begin{align}
 \mathrm{BR}(\mu\to e\gamma)&\simeq\frac{\alpha_{\rm em}}{768\pi\,G_F^2M^4}\Big(
 \big|(y_Ey_E^\dagger)_{e\mu}+(y_Ny_N^\dagger)_{e\mu}\big|^2\nonumber\\
 &\quad+\big|(y_E^\dagger y_E)_{e\mu}\big|^2\Big)+\mathrm{BR}_{Z_5},
 \label{eq:meg}
\end{align}
where the first term arises from the un-enhanced $\langle\Phi^0\Phi^{0*}\rangle$ and $\Phi^\pm\text{--}\nu_R$ loops (chirality flipped on the external muon leg), the second from the opposite-chirality $\langle\Phi^0\Phi^{0*}\rangle$ loop, and $\mathrm{BR}_{Z_5}\propto(Z_5v^2/M^2)^2\,(m_\tau/m_\mu)^2|(y_E)_{e\tau}(y_E)_{\tau\mu}|^2/G_F^2M^4$ is suppressed by $Z_5^2\propto\varepsilon_\sigma^{*4}\sim10^{-22}$ and is utterly negligible. Because the un-enhanced loop lacks the $(m_\tau/m_\mu)^2\ln^2(M^2/m_\tau^2)$ enhancement, the MEG~II limit~\cite{MEGII:2025gzr}, $\mathrm{BR}(\mu^+\to e^+\gamma)<1.5\times10^{-13}$ at 90\%~C.L., yields only a mild bound $|(y_Ey_E^\dagger)_{e\mu}|^{1/2}\lesssim0.1\,(M/1\TeV)$. The $\Phi^\pm\text{--}\nu_R$ contribution reproduces Eq.~(6) of Ref.~\cite{Mtskerashvili:2026} and is negligible for $y_N\ll10^{-2}$. As we show next, tree-level $\mu\to3e$ supersedes $\mu\to e\gamma$ by more than an order of magnitude in coupling strength.

\section{Low-energy probes and cosmological pincer}
\label{sec:clfv}

The off-diagonal, near-democratic $y_E$ that the flavour theorems require makes $\Phi^0$ exchange a tree-level source of charged-lepton flavour violation. Integrating out $\Phi^0$ gives
\begin{equation}
 \mathcal L_{\rm eff}\supset
 -\frac{(y_E)_{\alpha\beta}(y_E)^{*}_{\gamma\delta}}{2M^{2}}\,
 (\bar e_{L\alpha}\gamma^{\mu}e_{L\gamma})
 (\bar e_{R\delta}\gamma_{\mu}e_{R\beta}),
 \label{eq:leff4f}
\end{equation}
with no $Z_5$ suppression. This, not $\mu\to e\gamma$, is the dominant flavour constraint on benchmark~C0.

\begin{keyresult}{Tree-level $\mu\to3e$ and the SINDRUM/Mu3e wall}
From Eq.~\eqref{eq:leff4f},
\begin{equation}
 \mathrm{BR}(\mu\to3e)=\frac{\big|(y_E)_{ee}(y_E)^{*}_{\mu e}\big|^{2}
 +\big|(y_E)_{e\mu}(y_E)^{*}_{ee}\big|^{2}}{32\,G_F^{2}M^{4}}.
 \label{eq:mu3e}
\end{equation}
For uniform democratic $|y_E|=r_\tau=10^{-2}$ and $M=1\TeV$, the two equal terms sum to $\mathrm{BR}(\mu\to3e)\simeq4.6\times10^{-12}$, already exceeding the SINDRUM limit $1.0\times10^{-12}$~\cite{SINDRUM:1988} and requiring
\begin{equation}
 r_\tau\lesssim6.8\times10^{-3}\left(\frac{M}{1\TeV}\right).
 \label{eq:rtau_upper}
\end{equation}
Mu3e~\cite{Mu3e:2021} targets $\mathcal O(10^{-15})$ in Phase~I and $\mathcal O(10^{-16})$ after upgrades, probing down to $r_\tau\sim1.2\times10^{-3}\,(M/1\TeV)$ (Phase~I) and $6.8\times10^{-4}\,(M/1\TeV)$ (Phase~II).
\end{keyresult}

The same operator controls $\tau\to3\mu$, $\tau\to3e$, $\tau\to e\mu\mu$ and $\tau\to\mu ee$, currently bounded by Belle~II~\cite{BelleII:2024}, $\mathrm{BR}(\tau^{+}\to\mu^{+}\mu^{+}\mu^{-})<1.8\times10^{-8}$ and $\mathrm{BR}(\tau^{+}\to\mu^{+}\gamma)<7.5\times10^{-8}$ (90\%~C.L.), as well as muonium--antimuonium oscillation $M_\mu\leftrightarrow\bar M_\mu$ at a rate $\propto|(y_E)_{\mu e}(y_E)^{*}_{e\mu}|/M^{2}$, constrained by MACS~\cite{MACS:1999} ($P_{M\bar M}<8.3\times10^{-11}$). Tree-level $\mu N\to eN$ conversion vanishes because $\Phi$ carries no quark couplings under $X$; the process proceeds only through one-loop $\gamma/Z$ penguins, which remain comfortably below the SINDRUM~II bound~\cite{SINDRUMII:2006} ($7\times10^{-13}$) for $r_\tau\lesssim6.8\times10^{-3}$.

Cosmology supplies the opposing wall on benchmark~C0. Fixing $r_\tau n_\tau\mathcal{L}_\Lambda\simeq4.4\times10^{-9}$ from $m_\nu=0.05\eV$ (with $\tau$ dominance), the right-handed neutrinos thermalise whenever $\Gamma(\Phi\to\ell\nu_R)\gtrsim H(M)$. At $M=1\TeV$, $\Gamma(\Phi\to\ell\nu_R)/H(M)\sim1.4\times10^{13}\,n_\tau^2$, so avoiding thermalisation enforces an \emph{upper} bound $n_\tau\lesssim2.7\times10^{-7}$. Because $r_\tau n_\tau\mathcal{L}_\Lambda$ is fixed, this upper bound on $y_N$ translates directly into a \emph{lower} bound on $r_\tau$:
\begin{equation}
 r_\tau\gtrsim\frac{4.4\times10^{-9}}{\mathcal{L}_\Lambda\,n_\tau^{\max}}
 \simeq\begin{cases}
 5.4\times10^{-4} & (\mathcal{L}_\Lambda=30),\\
 1.6\times10^{-3} & (\mathcal{L}_\Lambda=10),
 \end{cases}
 \label{eq:rtau_lower}
\end{equation}
at $M=1\TeV$. Benchmark~C0 is therefore pinched from both sides: Eq.~\eqref{eq:rtau_upper} bounds $y_E$ from above via tree-level $\mu\to3e$, while $\Delta N_{\rm eff}$ bounds $y_N$ from above (and hence $y_E$ from below). For $\mathcal{L}_\Lambda=10$, the entire surviving democratic window $1.6\times10^{-3}\lesssim r_\tau\lesssim6.8\times10^{-3}$ yields $\mathrm{BR}(\mu\to3e)\gtrsim3\times10^{-15}$, placing it directly inside the reach of Mu3e~Phase~I. Table~\ref{tab:c0pincer} summarises these limits.

\begin{table}[t]
\centering\small
\begin{tabular}{@{}lcc@{}}
\toprule
Constraint ($M=1\TeV$, democratic $y_E$) & Bound on $r_\tau$\\\midrule
$\mathrm{BR}(\mu\to e\gamma)<1.5\times10^{-13}$ (MEG~II) & $\lesssim0.10$\\
$\mathrm{BR}(\mu\to3e)<1.0\times10^{-12}$ (SINDRUM) & $\lesssim6.8\times10^{-3}$\\
$\mathrm{BR}(\mu\to3e)<10^{-15}$ (Mu3e Phase~I) & $\lesssim1.2\times10^{-3}$ \\
$\Gamma/H(M)<1$ ($\Delta N_{\rm eff}$, $\mathcal{L}_\Lambda=30$) & $\gtrsim5.4\times10^{-4}$\\
$\Gamma/H(M)<1$ ($\Delta N_{\rm eff}$, $\mathcal{L}_\Lambda=10$) & $\gtrsim1.6\times10^{-3}$\\\bottomrule
\end{tabular}
\caption{Summary of the $\mu\to3e$ versus $\Delta N_{\rm eff}$ pincer on benchmark~C0 at $M=1\TeV$ for uniform democratic $|y_E|\simeq r_\tau$ and $m_\nu=0.05\eV$.}
\label{tab:c0pincer}
\end{table}

Finally, the one-loop contribution to the muon anomalous magnetic moment $a_\mu$ is doubly suppressed in this window: the chirally enhanced $m_\tau$-flip piece carries the same $Z_5\propto\varepsilon_\sigma^{*2}\sim10^{-11}$ suppression as the dipole, while the un-enhanced piece scales as $|y_E|^2 m_\mu^2/(96\pi^2 M^2)\sim10^{-15}$ for $r_\tau\sim10^{-3}$ and $M=1\TeV$, well below the experimental uncertainty of the final 2025 Fermilab measurement~\cite{Muong2:2025}, $a_\mu=(116592070.5\pm11.4_{\rm stat}\pm9.1_{\rm syst}\pm2.1_{\rm ext})\times10^{-11}$. Direct kinematic neutrino-mass searches (KATRIN~2025, $m_\nu<0.45\eV$ at 90\%~C.L.~\cite{Aker:2024}) and cosmological $\Delta N_{\rm eff}$ bounds from Planck~\cite{Planck:2018vyg} and newer CMB/BAO combinations remain compatible throughout the allowed window of Table~\ref{tab:c0pincer}. A dedicated quantitative analysis of electroweak precision shifts ($S$, $T$, $Z\to\ell^+\ell^-/\nu\bar\nu$), loop-induced Higgs decays ($h\to\gamma\gamma, Z\gamma$), collider slepton and $4\ell$ multilepton reinterpretations, LEP contact-interaction bounds on $M/|y_E|$, astrophysical familon cooling ($g_{Ae}\sim m_e/f$), and LHC $B-L$ $Z'$ dilepton limits is deferred to future work.

\section{Higher-order structure}
\label{sec:higher}

A reasonable worry about any construction built on a selection rule is whether it survives loop corrections. For the selection rule itself the answer is an all-orders statement.

\begin{keyresult}{All-order spurion rule}
To all orders in perturbation theory, every $X$-odd coupling that vanishes at a scale $\Lambda$ is regenerated as a series in which each term carries a net number of $Y_e^\dagger$ insertions equal to minus its $X$ charge: $Y_\nu,Y_3,Z_{6,7}\propto Y_e^\dagger\times(X\text{-even})$ and $Z_5\propto(Y_e^\dagger)^2\times(X\text{-even})$.
\end{keyresult}

\noindent\emph{Proof.} All couplings except $Y_e$ are $X$-invariant or carry definite $X$ charge. The loop expansion is generated by an $X$-symmetric action in which $Y_e$ is promoted to a field of charge $-1$; hence every $L$-loop contribution to a coupling of charge $q$ is a polynomial in $Y_e,Y_e^\dagger$ of net charge $-q$. $\square$

Thus Eq.~\eqref{eq:main} is the leading term of a series organised by the same rule. Two-loop terms modify the coefficient multiplying $y_EY_e^\dagger y_N$ but cannot change the flavour form of $M_\nu$ or the conclusions of Sec.~\ref{sec:flavour}. What higher orders \emph{can} change is the coefficient, and we quantify this by solving the coupled one-loop equations for $(g_{1,2,3},y_t,Y_e,y_E,y_N,Y_\nu)$ with \emph{two-loop} gauge $\beta$-functions, using the standard SM matrices $b_{ij}$ and, above $M$, those of the two-doublet extension, $b_i=(\tfrac{21}5,-3,-7)$, $b_{ij}=\begin{psmallmatrix}104/25&18/5&44/5\\6/5&8&12\\11/10&9/2&-26\end{psmallmatrix}$, with top-Yukawa terms $-(\tfrac{17}{10},\tfrac32,2)y_t^2$. The source term is Eq.~\eqref{eq:RG}, and the finite part is the constant in $\mathcal L_\Lambda$. We take $Y_\nu(\LUV)=0$ (benchmark C0), $M=1\TeV$ and $\tau$ dominance, and compare the resulting $\kappa_{\rm EW}\equiv Y_\nu(m_Z)/Y_\tau(m_Z)$ with the fixed-order formula $\kappa_{\rm naive}=\mathcal L_\Lambda y_Ey_N/16\pi^2$ evaluated with couplings at $M$ or at $\LUV$.

The result is reassuring. Two-loop gauge running changes $\kappa$ by less than $0.1\%$, and the resummation of logarithms changes the fixed-order value by $2\%$ to $18\%$ for $\LUV/M=10$ to $10^{10}$ (Table~\ref{tab:rgimproved}): a small, not an $O(1)$, correction. The dominant effect is the different gauge running of $Y_\nu$ (hypercharge coefficient $-\tfrac34g'^2$) and $Y_e$ ($-\tfrac{15}4g'^2$). The resummation also removes a $3\%$--$40\%$ ambiguity of the fixed-order result, which depends on whether the couplings are evaluated at $M$ or at $\LUV$; the two columns of the table bracket the resummed value. The practical conclusion is that perturbation theory is under control, and that the uncertainty of the prediction in benchmark C0 is dominated by the $O(1)$ constant in $\mathcal L_\Lambda$ and by the unknown $\LUV$, not by higher-order QCD or electroweak effects.

\begin{table}[t]
\centering\small
\setlength{\tabcolsep}{4pt}
\begin{tabular}{@{}rccc@{}}
\toprule
& \multicolumn{2}{c}{$\kappa_{\rm EW}/\kappa_{\rm naive}$} & \\
\cmidrule(lr){2-3}
$\LUV/M$ & at $M$ & at $\LUV$ & 2-loop gauge\\\midrule
$10$ & 0.978 & 1.013 & $<0.1\%$\\
$10^3$ & 0.940 & 1.042 & $<0.1\%$\\
$10^6$ & 0.887 & 1.086 & $0.02\%$\\
$10^{10}$ & 0.823 & 1.145 & $0.05\%$\\\bottomrule
\end{tabular}
\caption{RG-improved over fixed-order neutrino-mass ratio, with the fixed-order couplings evaluated at $M$ or at $\LUV$. The last column is the change from one-loop to two-loop gauge running.}
\label{tab:rgimproved}
\end{table}

The scope of this analysis should be stated honestly. The genuine two-loop $\beta$-functions of the quartic couplings, and of the Yukawa couplings of $\Phi$, are not included: they require the general formulae of Machacek--Vaughn and Luo \emph{et al.}~\cite{Machacek:1983tz,Luo:2002ti} implemented in a dedicated tool, and we do not reproduce them. The one-loop scalar $\beta$-functions used in Sec.~\ref{sec:scalar} do include the leptonic Yukawa couplings of $\Phi$ through their exact wave-function and $y^4$ terms.

\section{The scalar sector}
\label{sec:scalar}

The potential of Eq.~\eqref{eq:V} is that of a \emph{nearly inert doublet}: a $U(1)$-symmetric inert-doublet potential perturbed by the spurion terms $Y_3,Z_{5,6,7}$, which scale as $\varepsilon_\sigma^{*}$ or $\varepsilon_\sigma^{*2}$. We take $M^2\equiv Y_2$ and $\langle H^0\rangle=v/\sqrt2$, so that $Y_1=-\tfrac12Z_1v^2$ at leading order. The first question is whether the electroweak vacuum is the right one, and here the structure gives a clean answer.

\begin{keyresult}{Uniqueness of the electroweak vacuum}
Let $Z_5=Z_6=Z_7=Y_3=0$, $Y_1<0$, $Y_2=M^2>0$, and let the potential be bounded below (Eq.~\eqref{eq:bfb}). Then $(\langle H^0\rangle,\langle\Phi\rangle)=(v/\sqrt2,0)$ with $v^2=-2Y_1/Z_1$ is a local minimum iff $m_{H^\pm}^2>0$ and $m_{\Phi^0}^2>0$, and in that case it is the unique minimum: there is no inert-like point $(0,v')$, and no mixed or charge-breaking stationary point of the minimum type.
\end{keyresult}

\noindent\emph{Proof.} On the neutral directions $H^0=h/\sqrt2$, $\Phi^0=\varphi/\sqrt2$, $V=\tfrac12Y_1h^2+\tfrac12Y_2\varphi^2+\tfrac18Z_1h^4+\tfrac18Z_2\varphi^4+\tfrac14Z_{34}h^2\varphi^2$ with $Z_{34}\equiv Z_3+Z_4$. A point $(0,v')$ requires $v'^2=-2Y_2/Z_2<0$ and does not exist. A mixed stationary point has $\varphi^2=-Z_1(Z_{34}v^2+2M^2)/(Z_1Z_2-Z_{34}^2)$. By boundedness $Z_{34}>-\sqrt{Z_1Z_2}$. If $|Z_{34}|<\sqrt{Z_1Z_2}$ the denominator is positive, and $\varphi^2>0$ would require $Z_{34}v^2+2M^2<0$, i.e.\ $m_{\Phi^0}^2<0$, a contradiction. If $Z_{34}>\sqrt{Z_1Z_2}$ the stationary point exists but is a saddle. For charge-breaking directions $H=(0,h/\sqrt2)$, $\Phi=(c/\sqrt2,0)$ one has $|H^\dagger\Phi|=0$, so $Z_4$ drops out and the same argument applies with $Z_3$ and $m_{H^\pm}^2$. The symmetric point has $V=0>V(v,0)=-Y_1^2/2Z_1$. $\square$

This is a standard inert-doublet result~\cite{Ferreira:2004yd,Ivanov:2006yq,Ginzburg:2010wa} derived here in a few lines for our case. The spurion terms deform it by relative corrections of $O(\varepsilon_\sigma)$ and induce the small vev $\theta_\Phi$ of Eq.~\eqref{eq:thetaPhi}. Their effect on the spectrum is best displayed in the Higgs basis,
\begin{align}
 m_{H^\pm}^2&=M^2+\tfrac12Z_3v^2,\nonumber\\
 m_S^2&=m_{H^\pm}^2+\tfrac12(Z_4+Z_5)v^2,\nonumber\\
 m_A^2&=m_{H^\pm}^2+\tfrac12(Z_4-Z_5)v^2,
 \label{eq:spectrum}
\end{align}
with $h$--$S$ mixing $\cos(\beta-\alpha)\simeq-Z_6v^2/(m_S^2-m_h^2)$. The spectrum encodes three protected features. First, $m_S^2-m_A^2=Z_5v^2\propto\varepsilon_\sigma^{*2}\sim10^{-11}$, so $\Phi^0$ is a \emph{complex} field carrying an approximately conserved $X$ charge, with splitting $\Delta m_{SA}\sim Z_5v^2/2M\lesssim10^{-10}\GeV$. Second, the alignment of the Higgs couplings is automatic: deviations from the SM scale as $\cos(\beta-\alpha)\propto\varepsilon_\sigma\sim10^{-6}$, without tuning. Third, the charged--neutral splitting is controlled by $Z_4$ alone, $\Delta m\simeq|Z_4|v^2/4M$; the oblique parameter~\cite{Peskin:1990zt} is $T\simeq(\Delta m)^2/(5.6\times10^4\GeV^2)$ for small splittings with two degenerate neutral states, so $T\lesssim0.1$ requires $\Delta m\lesssim70\GeV$, i.e.\ $|Z_4|\lesssim4.6\,(M/1\TeV)$.

Beyond the vacuum, the couplings are constrained by boundedness and unitarity. For $Z_5=Z_6=Z_7=0$ the potential is bounded from below iff
\begin{equation}
 Z_1,Z_2>0,\quad Z_3>-\sqrt{Z_1Z_2},\quad Z_3+Z_4>-\sqrt{Z_1Z_2},
 \label{eq:bfb}
\end{equation}
and tree-level perturbative unitarity~\cite{Lee:1977eg,Kanemura:1993hm,Akeroyd:2000wc} requires the eigenvalues of the $2\to2$ scalar scattering matrix to satisfy $|\cdot|<8\pi$. For $Z_5=0$ these eigenvalues are
\begin{align}
 a_\pm&=\tfrac32(Z_1+Z_2)\pm\sqrt{\tfrac94(Z_1-Z_2)^2+(2Z_3+Z_4)^2},\nonumber\\
 b_\pm&=Z_{1,2},\quad
 c_\pm=\tfrac12(Z_1+Z_2)\pm\tfrac12\sqrt{(Z_1-Z_2)^2+4Z_4^2},\nonumber\\
 e_1&=f_+=Z_3+2Z_4,\quad e_2=f_-=Z_3,\nonumber\\
 f_1&=Z_3+Z_4,\quad p_1=Z_3-Z_4.
 \label{eq:unit}
\end{align}
We verified Eq.~\eqref{eq:unit} by constructing the full scattering matrix from $V$ and diagonalising it numerically (Appendix~\ref{app:num}): the nine distinct eigenvalues coincide with the set above to $10^{-6}$. Unitarity together with Eq.~\eqref{eq:bfb} bounds the portal couplings to $|Z_3|,|Z_4|\lesssim4\pi$ at tree level; the stronger constraint comes from running, which we turn to now.

\begin{strip}
Above $M$ the one-loop equations for the $X$-even couplings, with $G_4=\tfrac34(3g^4+2g^2g'^2+g'^4)$, $G_4'=\tfrac34(3g^4-2g^2g'^2+g'^4)$, $\mathcal G=3g^2+g'^2$ and $\gamma_\Phi\equiv\Tr(y_Ey_E^\dagger+y_Ny_N^\dagger)$, read
\allowdisplaybreaks
\begin{align}
 16\pi^2\beta_{Z_1}&=12Z_1^2+4Z_3^2+4Z_3Z_4+2Z_4^2+G_4-3Z_1\mathcal G+12Z_1y_t^2-12y_t^4,\nonumber\\
 16\pi^2\beta_{Z_2}&=12Z_2^2+4Z_3^2+4Z_3Z_4+2Z_4^2+G_4-3Z_2\mathcal G\nonumber\\
 &\quad+4\gamma_\Phi Z_2-4\Tr[(y_Ey_E^\dagger)^2+(y_Ny_N^\dagger)^2],\nonumber\\
 16\pi^2\beta_{Z_3}&=(Z_1+Z_2)(6Z_3+2Z_4)+4Z_3^2+2Z_4^2+G_4'\nonumber\\
 &\quad-3Z_3\mathcal G+(6y_t^2+2\gamma_\Phi)Z_3,\nonumber\\
 16\pi^2\beta_{Z_4}&=2(Z_1+Z_2)Z_4+8Z_3Z_4+4Z_4^2+3g^2g'^2\nonumber\\
 &\quad-3Z_4\mathcal G+(6y_t^2+2\gamma_\Phi)Z_4.
 \label{eq:rge}
\end{align}
\end{strip}

Contributions of $Y_e$ to $\beta_{Z_{3,4}}$ are of order $Y_e^2y_E^2\lesssim10^{-4}y_E^2$ and are dropped. The $X$-odd couplings renormalise multiplicatively up to spurion sources,
\begin{equation}
 16\pi^2\frac{d}{d\ln\mu}\{Y_3,Z_{6,7},Z_5\}=\mathcal A_{\rm odd}\{\cdots\}+\mathcal S_{\rm odd}[Y_e^\dagger],
\end{equation}
where $\mathcal A_{\rm odd}$ is built from $Z_{1\ldots4}$ and the gauge couplings (and, for $Z_5$, quadratic terms in $Z_{6,7}$), and the sources $\mathcal S_{\rm odd}$ carry an odd number of $Y_e^\dagger$; for instance $\mathcal S_{Y_3}=(Y_1+Y_2)\Tr(Y_e^\dagger y_E)$ is the wave-function mixing discussed in Sec.~\ref{sec:loop}. This is exactly what the all-order rule requires: if the $X$-odd couplings vanish at $\LUV$ they are regenerated only $\propto Y_e^\dagger$ and, for $Z_{6,7}$, $\propto Y_e^{\dagger3}y_E$, with size $\lesssim10^{-9}\ln(\LUV/M)$ for the couplings of Sec.~\ref{sec:flavour}. The selection rule is thus radiatively stable, as a technically natural statement must be.

\begin{figure*}[t]
\centering
\includegraphics[width=0.86\textwidth]{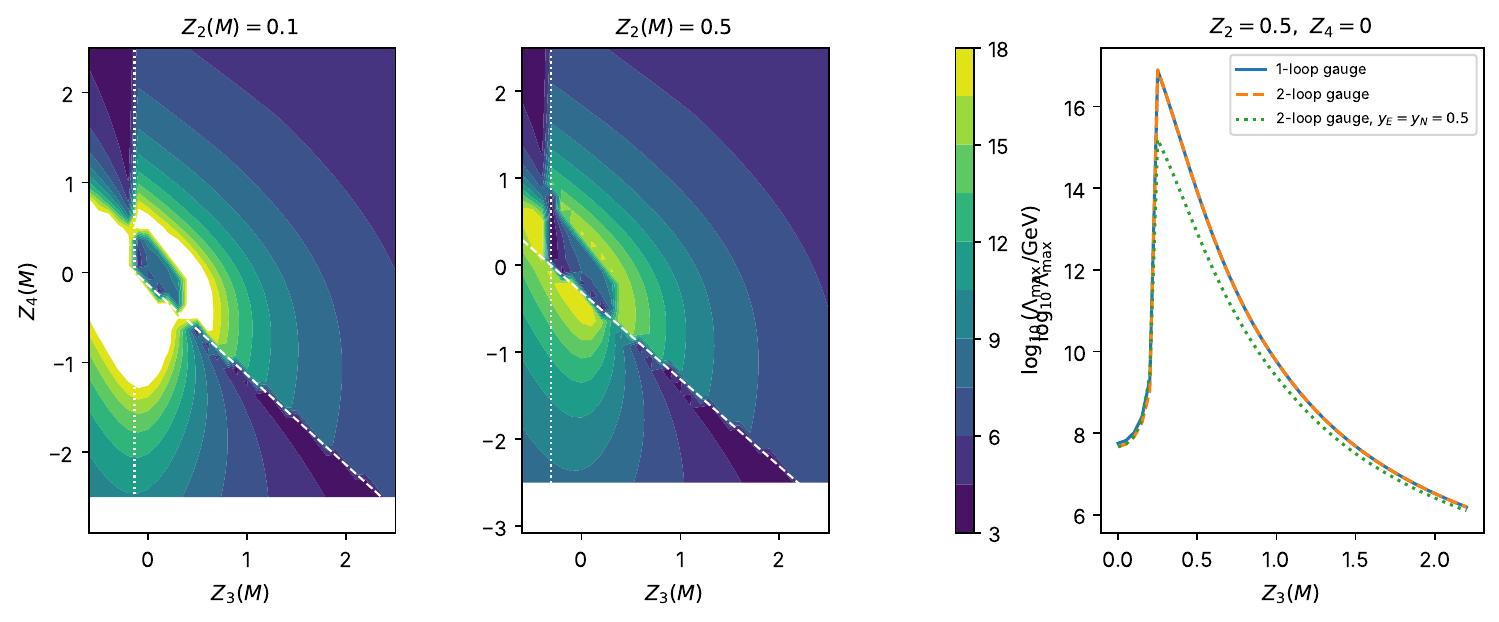}
\caption{Scale $\Lambda_{\max}$ (white: Planck scale) up to which the running remains perturbative and bounded from below, versus $Z_3(M),Z_4(M)$ for $M=1\TeV$ and two-loop gauge running. Dashed: tree-level boundary $Z_3+Z_4=-\sqrt{Z_1Z_2}$; dotted: $Z_3=-\sqrt{Z_1Z_2}$. Right: cross-section at $Z_2=0.5$, $Z_4=0$ for one-loop gauge running, two-loop gauge running, and with leptonic couplings $y_E=y_N=0.5$.}
\label{fig:reach}
\end{figure*}

Figure~\ref{fig:reach} turns Eq.~\eqref{eq:rge} into a statement about how far the model can be extrapolated. It shows the scale $\Lambda_{\max}$ at which the first of $|Z_i|>4\pi$ or a violation of Eq.~\eqref{eq:bfb} occurs, for SM initial conditions at $m_t$ and $M=1\TeV$. For $Z_3=Z_4=0$ the SM-like instability appears at $\sim5\times10^7\GeV$ at this order. Moderate positive portal couplings raise this scale through the positive $4Z_3^2+4Z_3Z_4+2Z_4^2$ term in $\beta_{Z_1}$: for $Z_2=0.5$ and $Z_4=0$ one finds $\Lambda_{\max}\simeq6\times10^9\GeV$ at $Z_3=1$ and $\simeq3\times10^6\GeV$ at $Z_3=2$, where perturbativity is lost. Two-loop gauge running changes these numbers by less than $20\%$, and leptonic couplings $y_E=y_N=0.5$ reduce $\Lambda_{\max}$ at $Z_3=1$ by a factor $\sim2.4$ through the $\gamma_\Phi$ and $y^4$ terms in $\beta_{Z_2}$. The absolute values are indicative: they use one-loop quartic running, for which the position of the SM-like instability is known to shift by orders of magnitude at higher order~\cite{Degrassi:2012ry,Buttazzo:2013uya}. The \emph{relative} effect of the portal couplings, which is what bounds them, is more robust, and requiring validity up to $\Lambda_F\sim f/\varepsilon_\sigma$ restricts $|Z_{3,4}|\lesssim O(1)$.

Finally, the flavon sector completes the scalar spectrum. Its potential, $V_\sigma=-\mu_\sigma^2|\sigma|^2+\lambda_\sigma|\sigma|^4+\lambda_{\sigma H}|\sigma|^2|H|^2+\lambda_{\sigma\Phi}|\sigma|^2|\Phi|^2$, is $X$-invariant, and with $\langle\sigma\rangle=f/\sqrt2$ one finds
\begin{equation}
 m_\rho^2=2\lambda_\sigma f^2,\quad m_A=0,\quad M^2\to M^2+\tfrac12\lambda_{\sigma\Phi}f^2,
\end{equation}
and the radial mode mixes with $h$ by $\theta_{\rho h}\simeq\lambda_{\sigma H}vf/(m_\rho^2-m_h^2)$. Two points deserve attention. Since $M\ll f$, the portal is constrained by $\lambda_{\sigma\Phi}\lesssim M^2/f^2$, a hierarchy tuning of the standard type that is not specific to the lepton mechanism. And with $Z_N$ gauged (Sec.~\ref{sec:dirac}), the Goldstone boson $A$ acquires a mass from operators $\sigma^N/M_{\rm Pl}^{N-4}$, becoming a pseudo-Goldstone boson with $m_A^2\sim f^{N-2}/M_{\rm Pl}^{N-4}$.

\section{Conclusion}
\label{sec:summary}

We set out to ask whether the Dirac neutrino mass could be tied to the charged-lepton mass by a symmetry, and the answer is a qualified yes. The symmetry $U(1)_X$ is derived from the interactions of the heavy doublet $\Phi$ and is unique up to hypercharge and lepton number. It forbids the neutrino Yukawa coupling and the $H^\dagger\Phi$ mixing but also the electron Yukawa coupling, so what survives is a spurion selection rule, $Y_\nu,\,H^\dagger\Phi\propto Y_e^*$, which holds to all orders in perturbation theory. The overall smallness of the neutrino mass is not explained: it is carried by $\kappa$, an input. Moreover, for generic spurion coefficients (benchmark~G) the tree-level induced vev of $\Phi$, $v'\simeq-0.71\,(a_3/c_e)\MeV$, dominates the loop contribution by $\sim16\pi^2/y_E$, landing directly in the $\MeV$ triple-point window of the neutrinophilic two-Higgs-doublet model~\cite{Mtskerashvili:2026} while adding $y_E$-mediated decay channels ($H^\pm\to\nu_L e_R$, $\Phi^0\to\ell^+\ell'^-$). The loop-dominated benchmark (C0), to which the flavour theorems apply, requires $a_{3,6}\lesssim10^{-6}$--$10^{-4}$ and $\lambda'\approx0$, a suppression we cannot motivate by a symmetry.

Within benchmark~C0 the structure is rich and tightly constrained. The neutrino spectrum inherits the charged-lepton hierarchy up to condition-number factors, with normal ordering and a very light $m_1\sim10^{-6}$--$10^{-4}\eV$ preferred; the mixing matrix is the Gram--Schmidt orthonormalisation of the $\Phi\,e_R$ coupling vectors; and couplings aligned with $Y_e$, in particular Froggatt--Nielsen structures acting on $e_R$, are excluded, so $y_E$ must be off-diagonal and near-democratic with $c_Ec_N\gtrsim3$. Because the $m_\tau$-enhanced neutral-$\Phi^0$ loop in $\mu\to e\gamma$ is suppressed by $Z_5\propto\varepsilon_\sigma^{*2}\sim10^{-11}$, the leading flavour constraint is instead tree-level $\Phi^0$-mediated $\mu\to3e$. Together with cosmological $\Delta N_{\rm eff}$ thermalisation, this pinches the democratic $M=1\TeV$ benchmark into $5.4\times10^{-4}\lesssim r_\tau\lesssim6.8\times10^{-3}$ for $\mathcal{L}_\Lambda=30$ ($1.6\times10^{-3}\lesssim r_\tau\lesssim6.8\times10^{-3}$ for $\mathcal{L}_\Lambda=10$, entirely within Mu3e Phase~I reach). Higher-order effects are under control: the RG-improved neutrino mass shifts the fixed-order result by $2$--$18\%$ and two-loop gauge running is negligible. The scalar sector is a nearly inert doublet whose vacuum is unique, whose neutral component is a nearly degenerate complex field, whose Higgs alignment is automatic, and whose $X$-odd couplings are radiatively stable; the portal couplings satisfy $|Z_{3,4}|\lesssim O(1)$ for validity up to the flavon scale. The Dirac nature is protected by gauged $B-L$ with a $Z_3$ remnant, and $X$ is secured against gravity as a discrete gauge $Z_N$ with $N\ge4$ ($Z_6$ when anomaly freedom is imposed).

Several problems remain open: a symmetry mechanism suppressing $Y_3,Z_{6,7}$ and $\lambda'$ below $10^{-6}$ of their spurion size; complete two-loop quartic and $\Phi$-Yukawa $\beta$-functions; a concrete discrete flavour model realising the democratic $\Phi\,e_R$ structure; and dedicated collider/cosmology analyses of the $B-L$ $Z'$, the familon, and the full $(v',M,|y_E|)$ phase map of benchmark~G.

\appendix
\section{Notation and conventions}
\label{app:notation}

Left-handed lepton doublets are $L_\alpha=(\nu_{L\alpha},e_{L\alpha})^T$ with $\alpha=e,\mu,\tau$; $\nu_{Ri}$ with $i=1,\dots,N_R$ are gauge-singlet right-handed neutrinos. The doublets $H$ and $\Phi$ have hypercharge $Y=\tfrac12$ and are written $\Phi=(\Phi^+,\Phi^0)^T$. For any doublet $X$, $\tilde X\equiv i\sigma_2X^*$; $\epsilon^{12}=+1$. The vev is $v=246\GeV$, and charged-lepton masses are $m_\ell=Y_ev/\sqrt2$ in the basis in which $Y_e$ is real and diagonal (the \emph{charged-lepton mass basis}, used throughout the flavour analysis). Lepton Yukawa couplings enter $\cL$ with a minus sign, Eq.~\eqref{eq:L}; the potential $V$ enters with a plus sign in $\cL=-V$. Flavour indices are suppressed whenever unambiguous. The symbols $L$ (lepton number, a charge) and $L_\alpha$ (the doublet) are distinguished by context; $\mathcal{L}_{\Lambda}\equiv \ln(\Lambda_{\rm UV}^{2}/M^{2})+1$ denotes the logarithm of Eq.~\eqref{eq:main}.

Singular values of a matrix $A$ are $s_1(A)\ge s_2(A)\ge\dots$; condition numbers are $c(A)=s_{\max}/s_{\min}$ over the non-zero singular values. Hypercharge is normalised as $Q=T_3+Y$, and for the gauge couplings we use $g\equiv g_2$, $g'\equiv g_Y$, and the GUT normalisation $g_1=\sqrt{5/3}\,g_Y$ in the gauge $\beta$-functions. The \emph{Higgs basis} is the basis of $(H,\Phi)$ in which only the first doublet has a vev; \emph{HB} superscripts denote quantities in that basis. A \emph{spurion} is a coupling promoted to a field with definite charge under a symmetry that the Lagrangian violates only through that coupling.

\section{Numerical verification details}
\label{app:num}

The analytical bounds of Secs.~\ref{sec:flavour} and~\ref{sec:scalar} were verified numerically with reproducible Monte Carlo and linear-algebra checks:
\begin{enumerate}\itemsep 2pt
\item \emph{Hierarchy-transfer and QR scans (Sec.~\ref{sec:flavour}):} For each of $N_R=2,3,4$, $8\times10^3$ complex matrices $y_E\in\mathbb C^{3\times3}$ and $y_N\in\mathbb C^{3\times N_R}$ were drawn with independent random phases in $[0,2\pi)$ and moduli sampled log-uniformly on $[\tfrac13,3]$. Every draw satisfied the sandwich inequalities of Sec.~\ref{sec:flavour}. For Table~\ref{tab:qrscan}, $6\times10^3$ draws per scenario were decomposed via Householder QR after reordering columns by $(\tau,\mu,e)$, comparing $|U_{\rm PMNS}|$ (from the SVD of $\widetilde M=y_EDy_N$) against $|Q|$ and recording the a priori Davis--Kahan indicator $\xi=\max_i\sqrt{B_{i+1,i+1}/B_{ii}}$.
\item \emph{Scattering-matrix unitarity eigenvalues (Sec.~\ref{sec:scalar}):} The full $2\to2$ tree-level scalar scattering matrix in the neutral ($Q=0$) and singly charged ($Q=+1$) two-particle basis of $(H^+,\Phi^+,h,\varphi_R,G^0,\varphi_I)$ was constructed directly from the quartic derivatives of Eq.~\eqref{eq:V} with $Z_5=Z_6=Z_7=0$ and diagonalised numerically across random test points in $(Z_1,Z_2,Z_3,Z_4)$; all nine distinct eigenvalues reproduced Eq.~\eqref{eq:unit} to a relative accuracy of $10^{-6}$.
\end{enumerate}

\end{document}